\documentclass[11pt,a4paper]{article}
\usepackage[T1]{fontenc}
\usepackage{amsmath,amssymb,amsfonts}
\usepackage{graphicx}
\usepackage{hyperref}
\usepackage[margin=1in]{geometry}

\begin{document}

\title{Annihilation and Creation Operators on the Two-Sphere via Coherent-State Quantization}

\author{A. Rabeie\\
\small Department of Physics, Razi University, Kermanshah, Iran\\
\small \texttt{rabeie@razi.ac.ir}}

\date{}

\maketitle

\begin{abstract}
We construct annihilation and creation operator components for a particle
moving on the two-dimensional sphere $S^2$ using coherent-state
quantization. The classical phase space is the cotangent bundle
$T^*(S^2)$, which admits an adapted complexification identified with the
complex sphere $S_{\mathcal C}^2$. Starting from the heat kernel on
$S^2$ and analytically continuing it to $S_{\mathcal C}^2$, we construct
coherent states and use their resolution of the identity to define a
Berezin--Klauder--Toeplitz quantization map. We derive explicit
spherical-harmonic matrix elements for the operators associated with
the three components of the complex coordinate vector
$\vec a=(a_1,a_2,a_3)$ and with their complex conjugates. We show that
the operators $O_{a_k}$ have the coherent states as right eigenvectors,
with eigenvalues $a_k$. The explicit expressions also exhibit
a formal relation between the two operator families. This construction provides
ladder-operator components adapted to the geometry of the two-sphere.
\end{abstract}
\section{Introduction}
\label{intro}

The construction of annihilation and creation operators is a central
ingredient in the algebraic formulation of quantum mechanics. For systems
with flat configuration spaces, these operators are usually introduced
through canonical position and momentum variables, as in the harmonic
oscillator. Their construction is less straightforward when the
configuration space is curved or has a nontrivial topology. In such
systems, the geometry of the configuration space is reflected in the
structure of the phase space and must therefore be taken into account
when defining the corresponding quantum operators.

A natural setting in which to investigate this issue is a particle moving
on the two-dimensional sphere, $S^2$. Its classical phase space is the
cotangent bundle $T^*(S^2)$, whose points consist of a position on the
sphere and a momentum tangent to it. The constraints associated with the
spherical geometry distinguish this system from a particle moving in
Euclidean space. Consequently, the usual Cartesian construction of
annihilation and creation operators cannot simply be transferred to the
sphere without adapting it to the geometry of the phase space.

Coherent states provide a useful framework for carrying out this
adaptation. They associate quantum states with points of a classical
phase space and, when they satisfy a resolution of the identity, provide
a direct means of mapping classical observables to operators. In
Berezin--Klauder--Toeplitz quantization, a phase-space function $f$ is
represented by the operator
\begin{equation}
    \widehat{f}
    =
    \int_{\Gamma}
    f(\chi)\,
    |\chi\rangle\langle\chi|\,
    d\mu(\chi),
    \label{eq:berezin_quantization}
\end{equation}
where $\Gamma$ is the phase space, $|\chi\rangle$ denotes a coherent
state, and $d\mu(\chi)$ is the measure entering the resolution of the
identity.

A complementary approach to the construction of annihilation and
creation operators is the complexifier method developed by Thiemann
\cite{Thiemann1,Thiemann2}. In this method, a suitable function on phase
space generates a complexification of the classical variables through
its Hamiltonian flow. The corresponding transformation is implemented
in the quantum theory by a similarity transformation involving the
quantized complexifier. In the Berezin--Thiemann framework, this idea
provides a systematic prescription for constructing operators
associated with complex phase space coordinates. Applications to the
harmonic oscillator and to a particle moving on a circle illustrate
that the method is not restricted to Cartesian configuration spaces
\cite{Ard1}.

In our previous works \cite{Ard4,Ard6}, we studied the phase-space
description of massive particles in $(1+d)$-dimensional de Sitter
spacetimes and used the identification of the relevant phase space with
the complex sphere $S_{\mathcal C}^{d}$ for $d=1,3$. Within the
Berezin--Thiemann framework, we constructed annihilation and creation
operators whose components are related to the position operators by
\begin{equation}
 \hat{A}_{k}
 =
 e^{-\hat{J}^{2}/(2\epsilon)}
 \hat{X}_{k}
 e^{\hat{J}^{2}/(2\epsilon)},
 \label{eq:previous_annihilation}
\end{equation}
and
\begin{equation}
 \hat{A}^{\dagger}_{k}
 =
 e^{\hat{J}^{2}/(2\epsilon)}
 \hat{X}_{k}
 e^{-\hat{J}^{2}/(2\epsilon)}.
 \label{eq:previous_creation}
\end{equation}
Here, $\hat{X}_{k}$ is the $k$th component of the position operator and
$\hat{J}^{2}$ is the total angular-momentum operator. We also showed
that, up to the normalization conventions adopted in those works, these
operators can be represented by Berezin integral quantization of the
complex coordinate functions $a_k$ and their complex conjugates
$\overline{a}_k$:
\begin{equation}
 O_{a_k}
 =
 \int_{S_{\mathcal C}^{d}}
 a_k\,|\Psi^\epsilon(\vec a)\rangle
 \langle\Psi^\epsilon(\vec a)|\,d\mu(\vec a),
 \label{oak}
\end{equation}
and
\begin{equation}
 O_{\overline{a}_k}
 =
 \int_{S_{\mathcal C}^{d}}
 \overline{a}_k\,|\Psi^\epsilon(\vec a)\rangle
 \langle\Psi^\epsilon(\vec a)|\,d\mu(\vec a).
 \label{oakbar}
\end{equation}
These results motivate the extension of the construction to the
two-sphere.

The aim of this paper is to construct the corresponding annihilation-
and creation-operator components for a particle moving on $S^2$. The
classical phase space is $T^*(S^2)$, and we use its isomorphic manifold, the
complex two-sphere $S_{\mathcal C}^{2}$, to parametrize the coherent
states. These states are obtained by
analytically continuing the heat kernel on $S^2$ to $S_{\mathcal C}^{2}$. 
Their resolution of the identity provides the measure
required to define the Berezin--Klauder--Toeplitz quantization map.

More specifically, we first describe the phase space $T^*(S^2)$ and
its identification with $S_{\mathcal C}^{2}$. We then construct the
heat-kernel coherent states and present the associated phase-space
measure and resolution of the identity. Finally, we apply the
Berezin--Klauder--Toeplitz map to the three components of the complex
coordinate vector $\vec a=(a_1,a_2,a_3)$ and to their complex
conjugates. This yields explicit operator expressions in the
spherical-harmonic basis. We also establish the action of the
annihilation-operator components on the coherent states as an
eigenvalue relation.

Our aim is to construct ladder-operator components adapted to the
geometry of the sphere, rather than to introduce formal analogues of
the familiar oscillator operators. The results extend the
coherent-state construction developed in our earlier studies to
$S^2$ and provide a starting point for further investigations of the
algebraic and operator-theoretic properties of these operators.
\section{The phase space of a particle moving on the sphere $S^{2}$}\label{SEC-dsAndPhaseSpace}
The phase space of a particle constrained to the unit sphere $S^{2}$
is the cotangent bundle $T^{*}(S^{2})$. In the standard Euclidean
embedding, it can be represented as
\begin{equation}
T^{*}(S^{2})=\Big\{(\vec{x},\vec{p}) \in \mathcal{R}^{3}\times \mathcal{R}^{3}
 \Big| x^{2}=r^{2}, \vec{x}\cdot\vec{p}=0 \Big\}
\end{equation}
Throughout this work we set $r=1$. The isomorphic manifold of this
cotangent bundle is the complex two-sphere $S_{\mathcal C}^{2}$ \cite{Hall}:
\begin{equation}
 \nonumber S_{\mathcal C}^{2}=\big \{\vec{a}\in \mathcal{C}^{3}|\vec{a} =
 \cosh(p)~\vec{x} +i \frac{\sinh(p)}{p}~\vec{p} \big \},
 \end{equation}
Here, $p=|\vec p|$, and the position and tangent-momentum vectors are parametrized by
\begin{displaymath}
 \vec{x}=\left\{ \begin{array}{ll}
 x_{1}=\sin \theta \cos \phi\\
 x_{2}=\sin \theta \sin \phi\\
 x_{3}= \cos \theta
 \end{array} \right.
 \end{displaymath}
 \begin{displaymath}
 \vec{p}=\left\{ \begin{array}{ll}
 p_{1}=\cos \theta \cos \phi~ p_{\theta}-\sin\phi ~p_{\phi}\\
 p_{2}=\cos \theta \sin \phi~ p_{\theta}+\cos\phi ~p_{\phi}\\
 p_{3}= -\sin \theta~ p_{\theta}
 \end{array} \right.
 \end{displaymath}
with $\theta\in[0,\pi]$ and $\phi\in[0,2\pi)$. The quantities $p_{\theta}$ and
$p_{\phi}$ are the components of the tangent momentum in the local orthonormal
frame $(e_{\theta},e_{\phi})$; they are not both canonical cotangent coordinates.
In particular,
\begin{equation}
 p^{2}=p_{1}^{2}+p_{2}^{2}+p_{3}^{2}=p_{\theta}^{2}+p_{\phi}^{2}.
\end{equation}
The components of a complex vector $\vec{a}\in S_{\mathcal C}^{2} $ , denoted
$\vec{a}=\big(a_{1},a_{2},a_{3}\big)$, can be parametrized as:
\begin{displaymath}
\vec{a}= \left\{ \begin{array}{ll}
 a_{1}=\cosh(p)~x_{1} +i \frac{\sinh(p)}{p}~p_{1}=\sin \theta_{a}\cos \phi_{a}\\
 a_{2}=\cosh(p)~x_{2} +i \frac{\sinh(p)}{p}~p_{2}=\sin \theta_{a} \sin \phi_{a}\\
 a_{3}=\cosh(p)~x_{3} +i \frac{\sinh(p)}{p}~p_{3}=\cos \theta_{a}\\
 \end{array} \right.
 \end{displaymath}
The complex angular variables are understood through analytic
continuation. Their real parts may be chosen in the ranges
\begin{eqnarray}
 0\leq Re(\theta_{a})\leq\pi,\qquad 0\leq Re(\phi_{a})<2\pi ,
\end{eqnarray}
and the complex bilinear constraint is $\vec a\cdot\vec a=1$.
\section{Coherent states}\label{sec:2}
We construct the coherent states from the heat kernel on the complexified sphere $S_{\mathcal C}^2$,
denoted by $\rho_{\epsilon}^{2}(\vec a,\vec x)$, following the construction of Hall and Mitchell.
  For points on the real sphere $S^2$, Hall and Mitchell express the heat kernel in the integral form
\begin{eqnarray}
\nonumber \rho_{\epsilon}^{2} = \frac{e^\frac{\epsilon}{8}}{\sqrt{2(\pi \epsilon)^{3}}}\int_{\theta}^{\pi}\sum_{n=-\infty}^{\infty} \frac{(-1)^{n}(\beta-2\pi n)e^{-\frac{(\beta-2\pi n)^{2}}{2\epsilon}}}{\sqrt{\cos\theta-\cos\beta}}d\beta ,\\
\end{eqnarray}
The expression can be rewritten as
\begin{eqnarray}
\nonumber \rho_{\epsilon}^{2}= \frac{-\epsilon e^\frac{\epsilon}{8}}{\sqrt{2(\pi \epsilon)^{3}}}\int_{\theta}^{\pi}\frac{\frac{d}{d\beta}\Big(\sum_{n=-\infty}^{\infty} (-1)^{n}e^{-\frac{(\beta-2\pi n)^{2}}{2\epsilon}}\Big)}{{\sqrt{\cos\theta-\cos\beta}}}d\beta,\\
\end{eqnarray} which leads to the spectral representation \cite{Ard2}:
\begin{equation}
\rho_{\epsilon}^{2}=\frac{1}{4\pi}\sum_{l=0}^{\infty}(2l+1)e^{\frac{-\epsilon l(l+1)}{2}} P_{l}(\cos \theta).
\end{equation}
After analytically continuing the variable $\vec{a}$ from $S^{2}$ to $S_{\mathcal C}^2$,
we define the heat kernel required for our construction by
\begin{equation}
\rho_{\epsilon}^{2}(\vec{a}, \vec{x})=\frac{1}{4\pi}\sum_{l=0}^{\infty}(2l+1)e^{\frac{-\epsilon l(l+1)}{2}} P_{l}(\cos \theta_{a}),
\end{equation}

Here, $\theta_a$ is the analytically continued angular variable associated with the real $\vec{x}$ and the complex $\vec{a}$, with $0\leq Re(\theta_a)\leq\pi$. Using
\begin{equation}
 P_{l}(\cos \theta_{a})=\frac{4\pi}{2l+1}\sum_{m=-l}^{l} Y^{*}_{l,m}(\theta, \phi)Y_{l,m}(\theta_a, \phi_a),
\end{equation}
we can rewrite the kernel as
\begin{equation}
\rho_{\epsilon}^{2}(\vec{a}, \vec{x})=\sum_{l=0}^{\infty}\sum_{m=-l}^{l}e^{\frac{-\epsilon l(l+1)}{2}}
Y^{*}_{l,m}(\theta, \phi)Y_{l,m}(\theta_a, \phi_a).
\end{equation}
We define the coherent states $|\Psi_{2}^{\epsilon}(\vec a)\rangle$ through
\begin{equation}
\rho_{\epsilon}^{2}(\vec{a}, \vec{x}) = \langle x | \Psi_{2}^{\epsilon}(\vec{a}) \rangle.
\end{equation}
Following the construction in Refs.~\cite{Ard4,Ard6}, we write these states as
\begin{eqnarray}
\nonumber |\Psi_{2}^{\epsilon}(\vec{a})\rangle =\frac{1}{\sqrt{\mathcal{N}_2}} \sum_{l=0}^{\infty}
\sum_{m=-l}^{l} e^{-\frac{\epsilon l(l+1)}{2}} Y_{l,m}( \theta_a, \phi_a) |l,m\rangle,\\ \label{cs1}
\end{eqnarray}
where the normalization factor is
\begin{eqnarray}
 {\mathcal N_{2}}=\sum_{l=0}^{\infty} \sum_{m=-l}^{l} e^{-\epsilon l(l+1)} \mid Y_{l,m}( \theta_a, \phi_a) \mid^{2}  <\infty,
 \end{eqnarray}
 and
 \begin{eqnarray}
 \mid x>=\sum_{l=0}^{\infty} \sum_{m=-l}^{l} Y_{l,m}(\theta, \phi) \mid l,m>~.
  \end{eqnarray}
Here, $Y_{l,m}(\theta_a,\phi_a)$ denotes the analytically continued spherical harmonic and is given by
\begin{equation}
Y_{l,m}(\theta_{a},\phi_{a})=\sqrt{\frac{(2l+1)(l-m)!}{4\pi(l+m)!}}P_{l,m}(\cos \theta_{a}) e^{i m\phi_{a}}.\label{Ylm1}
\end{equation}
Equivalent explicit representations follow by expressing the associated Legendre functions in terms of hypergeometric functions and finite sums:

\begin{eqnarray}
\nonumber|\Psi_{2}^{\epsilon}(\vec{a})\rangle &=&\frac{1}{\sqrt{\mathcal{N}_2}}
\sum_{l=0}^{\infty}\sum_{m=-l}^{l}
\frac{e^{-\frac{\epsilon l(l+1)}{2}}}{m!}
\left(\frac{a_{1}+ia_{2}}{2}\right)^{m}\\
\nonumber&\times&{}_{2}F_{1}\left(-l+m,l+m+1,m+1;\frac{1}{2}(1-a_{3})\right)\\
&\times&\sqrt{\frac{(2l+1)(l-m)!}{4\pi(l+m)!}}|l,m\rangle, \label{cs2}\\
\nonumber |\Psi_{2}^{\epsilon}(\vec{a})\rangle&=&\frac{1}{\sqrt{\mathcal{N}_2}}
\sum_{l=0}^{\infty}\sum_{m=-l}^{l}
\frac{e^{-\frac{\epsilon l(l+1)}{2}}}{m!}
\sqrt{\frac{(2l+1)(l-m)!}{4\pi(l+m)!}}\\
\nonumber&\times&\sum_{s=0}^{l-m}
\Big[\frac{(s+l+m)!(a_{3}-1)^{s}}{2(l-m-s)!s!(s+m)!}\\
&\times&\left(\frac{a_{1}+ia_{2}}{2}\right)^{m}\Big]|l,m\rangle.\label{cs3}
\end{eqnarray}
where ${}_{2}F_{1}(a,b;c;z)$ denotes the hypergeometric function.

 \section{The measure on $S_{\mathcal C}^{2}$} \label{sec:3}
The coherent states are normalized so that they resolve the identity on the Hilbert space spanned
by the spherical-harmonic basis:
  \begin{eqnarray}
 \mathbf{I}_{d}&=&\int_{\vec{x} \in S^{2}}\int_{\overrightarrow{x}. \overrightarrow{p}=0}
 \mid \Psi_{2}^{\epsilon}(\vec{a}) >< \Psi_{2}^{\epsilon}(\vec{a})\mid ~ d\mu_{2}(\vec{a}) \label{unity}\\
 \nonumber&=&\sum_{l,m} \sum_{l',m'}\delta_{ll'}\delta_{mm'}\mid l,m><l',m' \mid. \\
  \nonumber&=&\sum_{l=0}^{\infty}\sum_{m=-l}^{l}\mid l,m><l,m \mid.
 \end{eqnarray}
The phase-space measure $d\mu_2(\vec a)$ on $S_{\mathcal C}^{2}$ is given by \cite{Hall}:
 \begin{eqnarray}
  d\mu_{2}(\vec{a})&=&4 {\mathcal{N}_2}~\nu_{2}(2\epsilon,2p)
 \Big(\frac{\sinh(2p)}{2p}\Big)d\vec{x} d\vec{p},
 \end{eqnarray}
Here, $d\vec{x}\,d\vec{p}$ denotes the volume element induced by the metric on $S_{\mathcal C}^{2}$, as
calculated in Appendix \ref{measure}:
 \begin{eqnarray}
 \nonumber d\vec{x} d\vec{p}&=&\sqrt{det~g~}~d\theta d\phi dp_{\theta} dp_{\phi}\\
 &=&\sqrt{1+p^{2}}~\sin\theta d\theta d\phi dp_{\theta} dp_{\phi}.
 \end{eqnarray}
The function $\nu_2(\tau,R)$ is the heat kernel on the corresponding hyperbolic space:
 \begin{equation}
  \nu_{2}(\tau,R)=\frac{e^{\frac{-\tau}{8}}}{2\pi \tau \sqrt{\pi \tau}}\int_{R}^{\infty}
  \frac{\rho e^{\frac{-\rho^{2}}{2\tau}}d\rho}{\sqrt{\cosh \rho-\cosh R}}~.
 \end{equation}
The corresponding orthogonality relation, used above, is
 \begin{eqnarray}
 \nonumber&\delta_{ll'}\delta_{mm'}=\int_{\vec{x} \in S^{2}}\int_{\overrightarrow{x}. \overrightarrow{p}=0}
 \Big[4e^{-\frac{\epsilon}{2}[l(l+1)+l'(l'+1)]}&\\
 \nonumber&\times Y_{l,m}( \theta_a, \phi_a)Y^{*}_{l',m'}( \theta_a, \phi_a) \nu_{2}(2\epsilon,2p)
 \Big(\frac{\sinh(2p)}{2p}\Big)d\vec{x} d\vec{p}\Big].&\label{delta}\\
 \end{eqnarray}
 \section{Berezin–Klauder–Toeplitz quantization}
The resolution of the identity in Eq.~(\ref{unity}) defines a
Berezin--Klauder--Toeplitz quantization map. To a suitable classical
observable $f(\vec a)$ on $S_{\mathcal C}^{2}$, this map assigns the
operator
 \begin{eqnarray}
  \nonumber O_{f}=\int_{\overrightarrow{x} \in S^{2}}\int_{\overrightarrow{x}.\overrightarrow{p}=0}f(\vec{a})
  \mid \Psi_{2}^{\epsilon}(\vec{a}) >< \Psi_{2}^{\epsilon}(\vec{a})\mid d\mu_{2}(\vec{a}).\label{oper}\\
 \end{eqnarray}
In what follows, we apply this map to the complex coordinate functions $a_k$ and their complex conjugates.

 \subsection{Ladder and number-like operators} \label{sec:4}
As discussed above, the phase space of a particle moving on the two-sphere is represented by $S_{\mathcal C}^{2}$.
Motivated by the constructions for $d=1$ and $d=3$ in Refs.~\cite{Ard4,Ard6}, we define the annihilation- and
creation-operator components through the integral quantization maps in Eqs.~(\ref{oak}) and (\ref{oakbar}).

Owing to the complex structure of the phase space, the annihilation and creation operators naturally decompose
into three components. We first examine
the annihilation operator and derive its explicit components. We then obtain the corresponding expressions for
the creation operator. Finally, we use these operators to construct a number-like operator for a particle on the two-sphere.

\subsubsection{Components of the Annihilation Operator}
The phase space of a particle moving on the two-sphere is $S_{\mathcal C}^{2}$, with complex coordinate vector
\begin{equation}
 \vec{a}=(a_{1}, a_{2}, a_{3}).
\end{equation}
Accordingly, the annihilation operator on the two-sphere has three components:
\begin{equation}
 O_{\vec{a}}= (O_{a_{1}}, O_{a_{2}}, O_{a_{3}}).
 \end{equation}
We obtain these components by applying the Berezin--Klauder--Toeplitz map to each coordinate function:
 \begin{equation}
 O_{a_k}= \int_{S_{\mathcal C}^2}a_k \mid \Psi_{2}^{\epsilon}(\vec{a})\rangle\langle \Psi_{2}^{\epsilon}
 (\vec{a})\mid d\mu_{2}(\vec{a}).
 \end{equation}
Evaluation of the corresponding matrix elements gives the following expressions. In each sum, only terms for
which all angular-momentum labels are admissible (that is, $l\geq0$ and $|m|\leq l$ for both the ket and
the bra) are understood to contribute:

 For $O_{a_{1}}$:
 \begin{eqnarray}
 \nonumber O_{a_{1}}&=& \sum_{l=0}^{\infty}\sum_{m=-l}^{l} \frac{1}{2} e^{-\epsilon l} \Big [ b_{11} \mid l,m > <l-1,m+1 \mid \\
 \nonumber&&- b_{12}~\mid l,m > <l-1,m-1 \mid  \Big ]\\
 \nonumber&&+\sum_{l=0}^{\infty}\sum_{m=-l}^{l}\frac{1}{2} e^{\epsilon (l+1)} \Big [b_{21}\mid l,m > <l+1,m-1 \mid \\
 &&- b_{22}~\mid l,m > <l+1,m+1 \mid  \Big ], \label{Oa1}
 \end{eqnarray}

 For $O_{a_{2}}$:
\begin{eqnarray}
 \nonumber O_{a_{2}}&=& -\sum_{l=0}^{\infty}\sum_{m=-l}^{l} \frac{i}{2} e^{-\epsilon l} \Big [ b_{11} \mid l,m > <l-1,m+1 \mid \\
 \nonumber&&+ b_{12}~\mid l,m > <l-1,m-1 \mid  \Big ]\\
 \nonumber&&+\sum_{l=0}^{\infty}\sum_{m=-l}^{l}\frac{i}{2} e^{\epsilon (l+1)} \Big [b_{21}\mid l,m > <l+1,m-1 \mid \\
 &&+ b_{22}~\mid l,m > <l+1,m+1 \mid  \Big ], \label{Oa2}
 \end{eqnarray}

 For $O_{a_{3}}$:
 \begin{eqnarray}
 \nonumber O_{a_{3}}&=& \sum_{l=0}^{\infty}\sum_{m=-l}^{l} \Big [ e^{-\epsilon l}  c_{11} \mid l,m > <l-1,m \mid \\
 &&+ e^{\epsilon (l+1)} c_{22}~\mid l,m > <l+1,m \mid  \Big ], \label{Oa3}
 \end{eqnarray}
 where
 \begin{eqnarray}
 \nonumber b_{11}&=&\sqrt{\frac{(l-m-1)(l-m)}{(2l+1)(2l-1)}},\\
 \nonumber b_{12}&=&\sqrt{\frac{(l+m-1)(l+m)}{(2l+1)(2l-1)}},\\
 \nonumber b_{21}&=&\sqrt{\frac{(l-m+1)(l-m+2)}{(2l+1)(2l+3)}},\\
 \nonumber b_{22}&=&\sqrt{\frac{(l+m+1)(l+m+2)}{(2l+1)(2l+3)}},
 \end{eqnarray}
 \begin{eqnarray}
  c_{11}&=&\sqrt{\frac{(l-m)(l+m)}{(2l+1)(2l-1)}},\label{c11}\\
 c_{22}&=&\sqrt{\frac{(l-m+1)(l+m+1)}{(2l+1)(2l+3)}}.\label{c22}
 \end{eqnarray}
These operators are the three components of the annihilation operator. They satisfy the following coherent-state eigenvalue relation:
 \begin{equation}
 O_{a_{k}}|\Psi_{2}^{\epsilon}(\vec{a})> =a_{k} |\Psi_{2}^{\epsilon}(\vec{a})>. \qquad     k=1,2,3, \label{er}.
 \end{equation}
 An explicit calculation for one component is given in Appendix~\ref{App-CalculationOak}; the other components can be treated similarly.
 \subsubsection{Components of the Creation Operator}
We define the operators associated with the complex-conjugate coordinate functions as
 \begin{equation}
 O^{\dagger}_{a_{k}}=O_{\overline{a}_{k}}= \int_{S_{\mathcal C}^2}\overline{a}_{k} \mid \Psi_{2}^{\epsilon}(\vec{a})\rangle\langle \Psi_{2}^{\epsilon}(\vec{a})\mid ~ d\mu_{2}(\vec{a}).
 \end{equation}
A direct calculation yields the following formal relation between these operators and the annihilation-operator components:
 \begin{equation}
  O^{\dagger}_{a_{k}}=O_{\overline{a}_{k}}= O_{a_{k}}|_{\epsilon\rightarrow-\epsilon}. \qquad \qquad \qquad k=1,2,3 \label{cc3}
 \end{equation}
 The calculation for one component (the remaining components follow analogously) is presented in \ref{app.op.a3bar}.

The corresponding left-eigenvector relation is
 \begin{equation}
 <\Psi_{2}^{\epsilon}(\vec{a})|O_{\overline{a}_{k}}=\overline{a}_{k}<\Psi_{2}^{\epsilon}(\vec{a})|. \label{aer}
 \end{equation}
\subsubsection{The number-like operator}

In this subsection, we study the operator constructed from
the products of the creation and annihilation operator components:
\begin{equation}
\mathcal{O}=
O_{\overline{a}_{1}}O_{a_{1}}
+O_{\overline{a}_{2}}O_{a_{2}}
+O_{\overline{a}_{3}}O_{a_{3}}.
\label{Ototal}
\end{equation}
Using the explicit expressions derived in the preceding
subsections, we calculate the action of this operator on the
spherical-harmonic basis states $|l,m\rangle$.

Because the three components transform as a vector under rotations,
the operator $\mathcal{O}$ is rotationally invariant. It is therefore
diagonal in the spherical-harmonic basis, with eigenvalues that depend
only on $l$.

To determine these eigenvalues, we first consider the action of
the annihilation operators on a basis state $|l,m\rangle$.
Using Eqs.~(\ref{Oa1})--(\ref{Oa3}), we obtain
\begin{eqnarray}
\nonumber O_{a_1}|l,m\rangle
&=&\frac{e^{-\epsilon(l+1)}}{2}
\Big[
b_{11}^{(+)}|l+1,m-1\rangle\\
\nonumber
&-&b_{12}^{(+)}|l+1,m+1\rangle
\Big]
+\frac{e^{\epsilon l}}{2}
\Big[
b_{21}^{(-)}|l-1,m+1\rangle\\
&-&b_{22}^{(-)}|l-1,m-1\rangle
\Big],
\\
\nonumber O_{a_2}|l,m\rangle
&=&-\frac{i e^{-\epsilon(l+1)}}{2}
\Big[
b_{11}^{(+)}|l+1,m-1\rangle\\
\nonumber
&+&b_{12}^{(+)}|l+1,m+1\rangle
\Big]
+\frac{i e^{\epsilon l}}{2}
\Big[
b_{21}^{(-)}|l-1,m+1\rangle\\
&+&b_{22}^{(-)}|l-1,m-1\rangle
\Big],
\\
\nonumber O_{a_3}|l,m\rangle
&=&e^{-\epsilon(l+1)}c_{11}^{(+)}
|l+1,m\rangle
\\
&+&e^{\epsilon l}c_{22}^{(-)}
|l-1,m\rangle .
\label{actionOa}
\end{eqnarray}
Here, the coefficients with superscripts $(+)$ and $(-)$
are obtained from Eqs.~(\ref{Oa1})--(\ref{Oa3}) by replacing
$l$ with $l+1$ and $l-1$, respectively, in the corresponding
matrix elements.

Using the adjoint relation $O_{\overline{a}_k}=O_{a_k}^{\dagger}$, we can write
\begin{eqnarray}
\nonumber \langle l,m|\mathcal{O}|l,m\rangle
&=&\sum_{k=1}^{3}
\langle l,m|O_{a_k}^{\dagger}O_{a_k}|l,m\rangle\\
&=&\sum_{k=1}^{3}
\|O_{a_k}|l,m\rangle\|^2.
\end{eqnarray}

The contributions from the states with angular momentum
$l+1$ and $l-1$ are proportional to
\begin{eqnarray}
\left(c_{11}^{(+)}\right)^2
+\frac{1}{2}\left(b_{11}^{(+)}\right)^2
+\frac{1}{2}\left(b_{12}^{(+)}\right)^2
&=&\frac{l+1}{2l+1}, \label{upcontribution}\\
\left(c_{22}^{(-)}\right)^2
+\frac{1}{2}\left(b_{21}^{(-)}\right)^2
+\frac{1}{2}\left(b_{22}^{(-)}\right)^2&=&\frac{l}{2l+1}.
\label{downcontribution}
\end{eqnarray}
Combining Eqs.~(\ref{upcontribution}) and
(\ref{downcontribution}), we finally obtain
\begin{equation}
\langle l,m|\mathcal{O}|l,m\rangle
=\frac{l+1}{2l+1}e^{-2\epsilon(l+1)}+\frac{l}{2l+1}e^{2\epsilon l}.
\end{equation}

Consequently, the action of the operator $\mathcal{O}$ on the
spherical-harmonic basis states is given by
\begin{equation}
\mathcal{O}|l,m\rangle
=
\frac{l e^{2\epsilon l}
+(l+1)e^{-2\epsilon(l+1)}}{2l+1}
|l,m\rangle ,
\label{Ototalresult}
\end{equation}
or equivalently:
\begin{eqnarray}
\nonumber
\mathcal{O}=
\sum_{l=0}^{\infty}\sum_{m=-l}^{l}\Big(\frac{l e^{2\epsilon l}
+(l+1)e^{-2\epsilon(l+1)}}{2l+1}\Big)
|l,m\rangle\langle l,m| .\\
\end{eqnarray}
As expected from rotational invariance, the eigenvalues of
$\mathcal{O}$ are independent of the magnetic quantum number $m$.
Moreover, in the limit
$\epsilon\rightarrow 0$, the eigenvalues approach unity:
\begin{equation}
\lim_{\epsilon\rightarrow0}
\frac{l e^{2\epsilon l}
+(l+1)e^{-2\epsilon(l+1)}}{2l+1}
=1.
\end{equation}
Thus, in this limit, $\mathcal{O}$ approaches
the identity operator on the spherical-harmonic basis.

 \section{Conclusion}
\label{sec:conclusion}

In this work, we have constructed operator components associated with
the complex coordinate functions on the two-sphere $S^2$ within the
framework of coherent-state quantization. We described the classical
phase space of a particle constrained to the sphere as the cotangent
bundle $T^*(S^2)$ and used its isomorphic manifold
$S_{\mathcal C}^{2}$ to parametrize the coherent states. These states
were obtained from the heat kernel on the sphere by analytic
continuation to $S_{\mathcal C}^{2}$.

Using the coherent-state resolution of the identity, we defined a
Berezin--Klauder--Toeplitz quantization map from suitable functions on
$S_{\mathcal C}^{2}$ to operators on the Hilbert space spanned by the
spherical-harmonic basis. Applying this map to the three components
$a_k$ of the complex coordinate vector yielded explicit expressions
for the operators $O_{a_k}$, $k=1,2,3$. We also derived the
corresponding operators $O^{\dagger}_{a_{k}}=O_{\overline{a}_k}$ associated with the
complex-conjugate coordinate functions. The resulting expressions
are given in terms of matrix elements in the spherical-harmonic basis,
with the selection rules and coefficients determined by the standard
recurrence relations for spherical harmonics and associated Legendre
functions. We also constructed and diagonalized a rotationally invariant number-like operator on the two-sphere.

An important feature of the construction is that the annihilation
operators act on the coherent states according to
$O_{a_k}|\Psi_{2}^{\epsilon}(\vec a)\rangle
 = a_k|\Psi_{2}^{\epsilon}(\vec a)\rangle, \qquad k=1,2,3.$
For the operators associated with the complex-conjugate coordinates,
we introduced the corresponding left eigenvector relation
$ \langle\Psi_{2}^{\epsilon}(\vec a)|O_{\overline{a}_k}=\overline{a}_k\langle\Psi_{2}^{\epsilon}(\vec a)|.$
Furthermore, the explicit operator expressions exhibit the formal
parameter reversal relation
$\epsilon\mapsto-\epsilon$ between the two families. This relation
is an algebraic property of the displayed expressions.

Given the growing interest in extending quantum information theory to
non-flat spaces, such as the sphere, and the suitability of coherent
states for applications in quantum information, our coherent states
may offer a promising framework for further investigation and potential
applications in this area.

\appendix
\section{Some necessary relations }\label{app1}
For convenience, we collect several identities for spherical harmonics, associated Legendre functions, and Gegenbauer polynomials that are used in the calculations:
 \begin{eqnarray}
 \nonumber&&\sum_{m=-l}^{l}\frac{Y_{lm}^{*}(\theta_{a},\phi_{a})Y_{lm}(\theta_{x},\phi_{x})}{(2l+1)}\\
 \nonumber &&= \frac{P_{l} \big(\cos \theta_{a}\cos \theta_{x}+\sin \theta_{a}\sin \theta_{x}\cos(\phi_{a} -\phi_{x})\big)}{4\pi}\\
 \nonumber&&=C_{l}^{\frac{1}{2}} \big(\cos \theta_{a}\cos \theta_{x}+\sin \theta_{a}\sin \theta_{x} \cos(\phi_{a}-\phi_{x})\big),
 \end{eqnarray}
 \begin{eqnarray}
 \nonumber && (1-2 t \alpha+\alpha ^{2})^{-\lambda}=\sum_{n=0}^{\infty} C_{n}^{\lambda}(t) \alpha^{n}\\
 \nonumber &&C_{n}^{\frac{1}{2}}(t)=P_{n}(t),\\
 \nonumber &&x P_{l}^{m}(x)=\frac{(l-m+1)}{(2l+1)}P_{l+1}^{m}(x)+\frac{(l+m)}{(2l+1)}P_{l-1}^{m}(x),\\
 \nonumber &&C_{n}^{1}(\cos\varphi)=\frac{\sin[(n+1)\varphi]}{\sin\varphi}~,\\
 \nonumber && nC_{n}^{\lambda}(t)=2 \lambda(\ \,t\ \, C_{n-1}^{\lambda+1}(t)-C_{n-2} ^{\lambda+1}(t)\ \,),\\
 \nonumber && (2 \lambda+n)C_{n}^{\lambda}(t)=2 \lambda (C_{n}^{\lambda+1}(t)-t \ \,C_{n-1}^{\lambda+1}(t)).
 \end{eqnarray}
 \section{The metric-induced volume element on $S_{\mathcal C}^2$}\label{measure}
 To calculate the metric-induced volume element on $S_{\mathcal C}^{2}$, we use the Euclidean embedding
 in terms of $(\vec x,\vec p)$ and write the line element
 \begin{eqnarray}
 \nonumber(ds)^{2}&=&\sum_{i=1}^{3}(dx_{i})^{2}+\sum_{j=1}^{3}(dp_{j})^{2}\\
 \nonumber &=& g_{11}(d\theta)^{2}+g_{12}d\theta d\phi+g_{13}d\theta dp_{\theta}+g_{14}d\theta dp_{\phi}\\
 \nonumber &+&g_{21} d\phi d\theta+g_{22} (d\phi)^{2}+g_{23}d\phi dp_{\theta}+g_{24}d\phi dp_{\phi}\\
 \nonumber &+&g_{31} dp_{\theta} d\theta+g_{32} dp_{\theta}d\phi+g_{33}(dp_{\theta})^{2}+g_{34}dp_{\theta} dp_{\phi}\\
 \nonumber &+&g_{41} dp_{\phi} d\theta+g_{42}dp_{\phi}d\phi+g_{43}dp_{\phi}dp_{\theta}+g_{44}(dp_{\phi})^{2}\\
 \end{eqnarray}
 The corresponding metric matrix is
\begin{equation}
M =
\left(
\begin{array}{cccc}
 g_{11} & g_{12} & g_{13} & g_{14}\\
 g_{21} & g_{22} & g_{23} & g_{24}\\
 g_{31} & g_{32} & g_{33} & g_{34}\\
 g_{41} & g_{42} & g_{43} & g_{44}
\end{array}
\right).
\end{equation}
 where
 \begin{displaymath}
 \left\{ \begin{array}{ll}
 g_{11}=1+p^{2}_{\theta}\\
 g_{22}=p^{2}_{\theta}+p^{2}_{\phi}+\sin^{2}\theta (1-p^{2}_{\theta})\\
 g_{33}=g_{44}=1\\
 g_{12}=g_{21}=\sin\theta ~p_{\theta}~ p_{\phi}\\
 g_{13}=g_{14}=g_{31}=g_{41}=g_{34}=g_{43}=0\\
 g_{23}=g_{32}=-\cos\theta~ p_{\phi} \\
 g_{24}=g_{42}=\cos\theta~ p_{\theta}\\
 \end{array} \right.
 \end{displaymath}
 Its determinant is
 \begin{equation}
 det~g=\sin^{2}\theta(1+p^{2}_{\theta}+p^{2}_{\phi})=\sin^{2}\theta(1+p^{2}).
 \end{equation}
 The resulting metric-induced volume element is therefore
  \begin{eqnarray}
 \nonumber d\vec{x} d\vec{p}&=&\sqrt{det~g~}~d\theta d\phi dp_{\theta} dp_{\phi}\\
 &=&\sqrt{1+p^{2}}~\sin\theta d\theta d\phi dp_{\theta} dp_{\phi}.
 \end{eqnarray}
\section{Applying the $O_{a_{3}}$ on $|\Psi_{2}^{\epsilon}(\vec{a})>$}\label{App-CalculationOak}

 Applying this operator to $|\Psi_{2}^{\epsilon}(\vec a)\rangle$ gives
 \begin{eqnarray}
 \nonumber && O_{a_{3}}|\Psi_{2}^{\epsilon}(\vec{a})>=\sum_{l=0}^{\infty}\sum_{m=-l}^{l}
  \Big [e^{-\epsilon l} c_{11}\mid l,m ><l-1,m \mid  \\
 \nonumber &+& e^{\epsilon (l+1)} c_{22}\mid l,m ><l+1,m \mid \Big]\\
 \nonumber & \times& \frac{1}{\sqrt{\mathcal{N}_2}} \sum_{l',m'} e^{-\frac{\epsilon l'(l'+1)}{2}}
  Y_{l',m'}( \theta_a, \phi_a) |l',m'\rangle\\
  \nonumber&=&\sum_{l=0}^{\infty}\sum_{m=-l}^{l} \Big [\frac{e^{-\epsilon (l)}}{\sqrt{\mathcal{N}_2}}~
   c_{11} e^{-\frac{\epsilon (l-1)l}{2}} Y_{l-1,m}\mid l,m >  \\
 \nonumber &+&\sum_{l=0}^{\infty}\sum_{m=-l}^{l} \Big [\frac{e^{\epsilon (l+1)}}{\sqrt{\mathcal{N}_2}}~
 c_{22} e^{-\frac{\epsilon (l+1)(l+2)}{2}} Y_{l+1,m}\mid l,m > \Big] \\
 \nonumber&=&\frac{1}{\sqrt{\mathcal{N}_2}}\sum_{l=0}^{\infty}\sum_{m=-l}^{l}
  e^{-\frac{\epsilon l(l+1)}{2}}\\
  &\times&\underbrace{\Big [ c_{11} Y_{l-1,m}+c_{22}Y_{l+1,m}\Big]}_{\Phi_{lm}} \mid l,m >.
 \end{eqnarray}
 Using Eqs.~(\ref{cs1}), (\ref{Ylm1}), (\ref{c11}), and (\ref{c22}), we obtain
\begin{eqnarray}
 \nonumber && \Phi_{lm}=\sqrt{\frac{(l-m)(l+m)}{(2l+1)(2l-1)}}\sqrt{\frac{(2l-1)(l-m-1)!}{4\pi(l+m-1)!}} \\
 \nonumber &\times&P_{l-1,m}(\cos \theta_{a}) e^{i m \phi_{a}}+\sqrt{\frac{(l-m+1)(l+m+1)}{(2l+1)(2l+3)}}\\
 \nonumber &\times&\sqrt{\frac{(2l+3)(l-m+1)!}{4\pi(l+m+1)!}}P_{l+1,m}(\cos \theta_{a}) e^{i m \phi_{a}}  \\
  \nonumber&=&\sqrt{\frac{(l-m)!}{4\pi (2l+1)(l+m)!}}e^{i m \phi_{a}} \\
 \nonumber &\times& \underbrace{\Big[(l+m)P_{l-1,m}(\cos \theta_{a})+(l-m+1)P_{l+1,m}(\cos \theta_{a}) \Big]}_{(2l+1)
 \cos\theta_{a}P_{lm}(\cos \theta_{a})}\\
 \nonumber&=&\sqrt{\frac{(2l+1)(l-m)!}{4\pi(l+m)!}}\cos \theta_{a}~P_{l,m}(\cos \theta_{a}) e^{i m\phi_{a}}\\
  &=&\cos \theta_{a}~Y_{l,m}(\theta_{a},\phi_{a}).
 \end{eqnarray}
 It follows that
 \begin{equation}
 \nonumber  O_{a_{3}}|\Psi_{2}^{\epsilon}(\vec{a})>=\cos \theta_{a}\,|\Psi_{2}^{\epsilon}(\vec{a})\rangle=a_{3}|\Psi_{2}^{\epsilon}(\vec{a})\rangle.
 \end{equation}
\section{Determination of operator  $O_{\overline{a}_{3}}$}\label{app.op.a3bar}
As an example, we calculate the operator associated with
$\overline a_3=\overline{\cos\theta_a}=2\sqrt{\frac{\pi}{3}}\,Y_{10}^{*}(\theta_a,\phi_a)$. The other
components can be treated analogously.
 \begin{eqnarray}
 \nonumber O_{\overline{a}_{3}}&=&\int_{\vec{x} \in S^{2}}\int_{\overrightarrow{x}. \overrightarrow{p}=0}
 \overline{a}_{3}\mid \Psi_{2}^{\epsilon}(\vec{a}) >< \Psi_{2}^{\epsilon}(\vec{a})\mid ~ d\mu_{2}(\vec{a})\\
 \nonumber&=&\int_{\vec{x} \in S^{2}}\int_{\overrightarrow{x}. \overrightarrow{p}=0}
 \Big [ \sum_{l=0}^{\infty}\sum_{m=-l}^{l}\frac{ e^{-\frac{\epsilon l(l+1)}{2}}}{\sqrt{\mathcal{N}_2}}
 Y_{l,m}( \theta_a, \phi_a) |l,m\rangle\\
 \nonumber&\times&\sum_{l',m'}\frac{ e^{-\frac{\epsilon l'(l'+1)}{2}}}{\sqrt{\mathcal{N}_2}} \big(\cos\theta_{a}Y_{l',m'}( \theta_a, \phi_a)\big)^{*} <l',m'\mid \\
  \nonumber&\times&\Big (4 {\mathcal{N}_2}~\nu_{2}(2\epsilon,2p) \Big(\frac{\sinh(2p)}{2p}\Big)d\vec{x} d\vec{p}\Big )\Big ].
 \end{eqnarray}
 Using the recurrence relation collected in~\ref{app1}
 \begin{eqnarray}
 \nonumber \cos\theta_{a} P_{l'}^{m'}(\cos\theta_{a})&=&\frac{(l'-m'+1)}{(2l'+1)}P_{l'+1}^{m'}(\cos\theta_{a})\\
 \nonumber &+&\frac{(l'+m')}{(2l'+1)}P_{l'-1}^{m'}(\cos\theta_{a}),
 \end{eqnarray}
 and evaluating the integrals, we obtain
 \begin{eqnarray}
 \nonumber O_{\overline{a}_{3}}&=&\sum_{l,m,l',m'}\Big[4e^{-\frac{\epsilon}{2}[l(l+1)+l'(l'+1)]}\mid l,m ><l',m'\mid \\
 \nonumber &\times& \sqrt{\frac{(l'-m'+1)(l'+m'+1)}{(2l'+1)(2l'+3)}}
 \int_{\vec{x} \in S^{2}}\int_{\overrightarrow{x}. \overrightarrow{p}=0}\\
 \nonumber &\times& Y_{l,m}( \theta_a, \phi_a)Y^{*}_{l'+1,m'}( \theta_a, \phi_a) \nu_{2}(2\epsilon,2p)\\
 \nonumber &\times& \Big(\frac{\sinh(2p)}{2p}\Big)d\vec{x} d\vec{p}\Big]\\
  \nonumber &+&\sum_{l,m,l',m'}\Big[4e^{-\frac{\epsilon}{2}[l(l+1)+l'(l'+1)]}\mid l,m ><l',m'\mid \\
 \nonumber &\times& \sqrt{\frac{(l'-m')(l'+m')}{(2l'+1)(2l'-1)}}
  \int_{\vec{x} \in S^{2}}\int_{\overrightarrow{x}. \overrightarrow{p}=0}\\
 \nonumber &\times& Y_{l,m}( \theta_a, \phi_a)Y^{*}_{l'-1,m'}( \theta_a, \phi_a) \nu_{2}(2\epsilon,2p)\\
 \nonumber &\times& \Big(\frac{\sinh(2p)}{2p}\Big)d\vec{x} d\vec{p}\Big].\\
 \end{eqnarray}
 Applying the orthogonality relation (\ref{delta}), we obtain
 \begin{eqnarray}
 \nonumber O_{\overline{a}_{3}}&=&\sum_{l,m,l',m'}\Big [\delta_{l-1,l'}\delta_{m,m'}\sqrt{\frac{(l'-m'+1)(l'+m'+1)}{(2l'+1)(2l'+3)}} \\
 \nonumber&\times&e^{\epsilon (l'+1)} \mid l,m ><l',m'\mid +\delta_{l+1,l'}\delta_{m,m'}\\
 \nonumber &\times&e^{-\epsilon l'}\sqrt{\frac{(l'-m')(l'+m')}{(2l'+1)(2l'-1)}} \mid l,m ><l',m'\mid \Big] \\
 \nonumber &=&\sum_{l,m }\Big[e^{\epsilon l}\sqrt{\frac{(l-m)(l+m)}{(2l+1)(2l-1)}} \mid l,m ><l-1,m\mid \Big] \\
 \nonumber&+&\sum_{l,m }\Big[e^{-\epsilon (l+1)}\sqrt{\frac{(l-m+1)(l+m+1)}{(2l+1)(2l+3)}}\\
 \nonumber &\times& \mid l,m ><l+1,m\mid \Big]\\
 \nonumber &=& \sum_{l=0}^{\infty}\sum_{m=-l}^{l} \Big [ e^{\epsilon l}  c_{11} \mid l,m > <l-1,m \mid \\
 &&+ e^{-\epsilon (l+1)} c_{22}~\mid l,m > <l+1,m \mid  \Big ]. \label{op.a3bar}
 \end{eqnarray}
 Comparing Eqs.~(\ref{Oa3}) and (\ref{op.a3bar}), we obtain
  \begin{equation}
  O_{\overline{a}_{3}}= O_{a_{3}}|_{\epsilon\rightarrow-\epsilon}.
 \end{equation}

\end{document}